# Anomalous Diffraction in Highly Delithiated $LiNiO_2$: Evidence for H2/H3 Interstratification

Ian Monchesky[1], Ashlea Patterson[2,3], Raphaële J. Clément[2,3,4], Penghao Xiao[1*]

1. *Department of Physics and Atmospheric Science, Dalhousie University, Halifax, NS, B3H 4R2, Canada*

2. *Materials Department, University of California, Santa Barbara, CA 93106, USA*

3. *Materials Research Laboratory, University of California, Santa Barbara, CA 93106, USA*

4. *Max Planck Institute for Solid State Research, 70569, Stuttgart, Germany*

* *Email: pxiao@dal.ca*

## ABSTRACT

Accurate characterization of the structure of Ni-rich layered oxide cathodes at high states of charge is essential for understanding their capacity degradation. In $LiNiO_2$ (LNO), the final H2–H3 phase transition during delithiation is accompanied by a substantial decrease in the c lattice parameter. An unresolved feature of the H3 phase is that the (101) reflection is substantially higher relative to the (003) and (104) reflections than predicted by the conventional $R\bar{3}m$ structural model. Although several structural models have been proposed to account for this discrepancy, the underlying structural disorder remains unclear. Here, through explicit simulations of X-ray diffraction patterns, we demonstrate that interstratification of H2 layers within the H3 structure accounts for both the anomalous peak-height ratios and the anisotropic peak broadening. The model also reproduces the experimentally observed changes upon charging, particularly the substantial increase in the (101)/(003) peak-height ratio while the integrated-intensity ratio remains unchanged. Analysis of diffraction patterns obtained at different stages of cycling suggests that residual H2 layers tend to cluster and that their fraction increases during cycling, consistent with progressive Li trapping. These findings resolve the discrepancies in the structural models proposed for LNO at high states of charge and provide insight into the origin of capacity degradation.

# INTRODUCTION

Ni-rich layered oxides have garnered interest as high energy density Li-ion cathodes, due to a combination of high specific capacities (200–250 mAh $g^{-1}$) and high operating potential (around 4.3 V vs $Li^+/Li$). [1] However, their cycling stability remains limited, particularly when operated at high states of charge (SOC), where substantial structural changes occur. [2,3] Hence, an accurate structural model of these materials at high SOCs is essential for understanding the mechanisms underlying capacity degradation.

Despite extensive studies of the end-member $LiNiO_2$ (LNO) system, its structure at high SOC remains a subject of debate. Conventional structural models based on the $R\bar{3}m$ space group cannot adequately reproduce the experimental X-ray diffraction (XRD) pattern obtained on charge to 4.3 V. Specifically, the height of the (101) peak relative to those of the (003) and (104) peaks is substantially underestimated. To explain this discrepancy, Ikeda et al. proposed that 15% of the Ni migrates from the Ni layers to tetrahedral sites in the Li layers, altering the structure factors of these reflections. They also attributed the broadening of the (10***l***) reflections to O1 stacking faults. [4] However, Nguyen et al. found that significant Ni occupancy of tetrahedral sites in the Li layers was inconsistent with SQUID magnetometry and solid-state NMR results. [5] Bautista Quisbert et al. also attributed the anisotropic peak broadening to O1 stacking faults and observed local O1 domains after prolonged potentiostatic charging at 4.3 V. [6] In contrast, Zhang et al. found no diffraction evidence of O1 stacking fault formation during galvanostatic charging without prolonged voltage holds. [7] Juelsholt et al. further showed that an O3/O1 stacking-fault model could not adequately reproduce the experimental diffraction pattern at 4.3 V. [3] They obtained a better fit with strongly anisotropic displacement parameters combined with anisotropic peak broadening. Although this phenomenological approach improves the refinement of the experimental XRD patterns, the underlying structural disorder remains unclear. Resolving this discrepancy is important because the various structural models imply different modes of structural degradation.

Recent studies of capacity degradation in Ni-rich layered oxides provide a physical basis for an alternative structural model. For example, Xu et al. identified the formation of a fatigued phase in $LiNi_{0.8}Mn_{0.1}Co_{0.1}O_2$, in which approximately 25% of the initial Li content becomes trapped at the end of charge. [8] First-principles kinetic Monte Carlo simulations by Xiao revealed that the formation of a $Ni_5O_8$-like densified phase at the surface of LNO particles selectively hinders the extraction of Li at high states of charge. [9] The repulsive interactions between Li and Ni occupying neighboring sites in the Li layers raise the energy of Li in the densified surface phase. At higher Li contents, Li–Li repulsive interactions within the layered LNO structure also destabilize Li, resulting in a relatively small energy penalty for Li entering the densified surface phase. Once the Li content decreases to approximately 25%, however, the remaining Li occupy low-energy ordered sites in the H2 phase without nearest-neighbor Li in the same layer. Migration of these Li into the densified surface phase becomes energetically costly, suppressing the formation of Li vacancies necessary for H3 nucleation. In contrast, the thermodynamic effect of lattice pinning by the surface phase was estimated to increase the equilibrium charging voltage by less than 0.06 V, even when the interlayer spacing of the entire H3 structure was constrained to that of H2. [9] This kinetic mechanism provides a physical basis for the interstratification of H2 and H3 layers. Given the predominantly two-dimensional nature of Li diffusion, even localized surface densification a few atomic layers thick may hinder Li extraction sufficiently to prevent the H2–H3 transition in some layers but not others. Therefore, extensive surface densification is not required for a small fraction of H2 layers to persist within the predominantly H3 structure during the first charge. As surface densification progresses during cycling, additional H2 layers may become kinetically trapped, either as interstratified layers within H3 domains or as larger H2 domains that give rise to distinct diffraction peaks. This hypothesis is consistent with the increasingly incomplete Li extraction observed in the electrochemical measurements of Bautista Quisbert et al. and the increase in residual Li content at 4.3 V from 0.03 to 0.16 per formula unit over the first ten cycles reported by Nguyen et al. [5,6]

In this work, we investigate H2/H3 interstratification as the structural origin of the anomalous diffraction peak profiles of LNO at high SOCs. Figure 1 illustrates the structural differences between H2/H3 interstratification, tetrahedral Ni occupation, and O1 stacking fault formation. We simulate XRD patterns for these three structural models as a function of defect fraction and further examine the effect of the spatial distributions of residual H2 layers in the interstratification model. We demonstrate that interlayer-spacing disorder arising from H2/H3 interstratification provides a unified explanation for the anomalous (101) / (003) and (101) / (104) peak-height ratios and the anisotropic peak broadening. The diffraction features previously attributed to tetrahedral Ni occupation or O1 stacking faults can thus be explained by the local persistence of H2 layers at the end of charge. Furthermore, the model reproduces the evolution of these diffraction features over the first ten cycles, consistent with the progressive accumulation of kinetically trapped Li. These findings resolve the long-standing discrepancies between conventional structural models and experimental XRD patterns of LNO at high SOCs and provide a mechanism for the observed structural degradation.

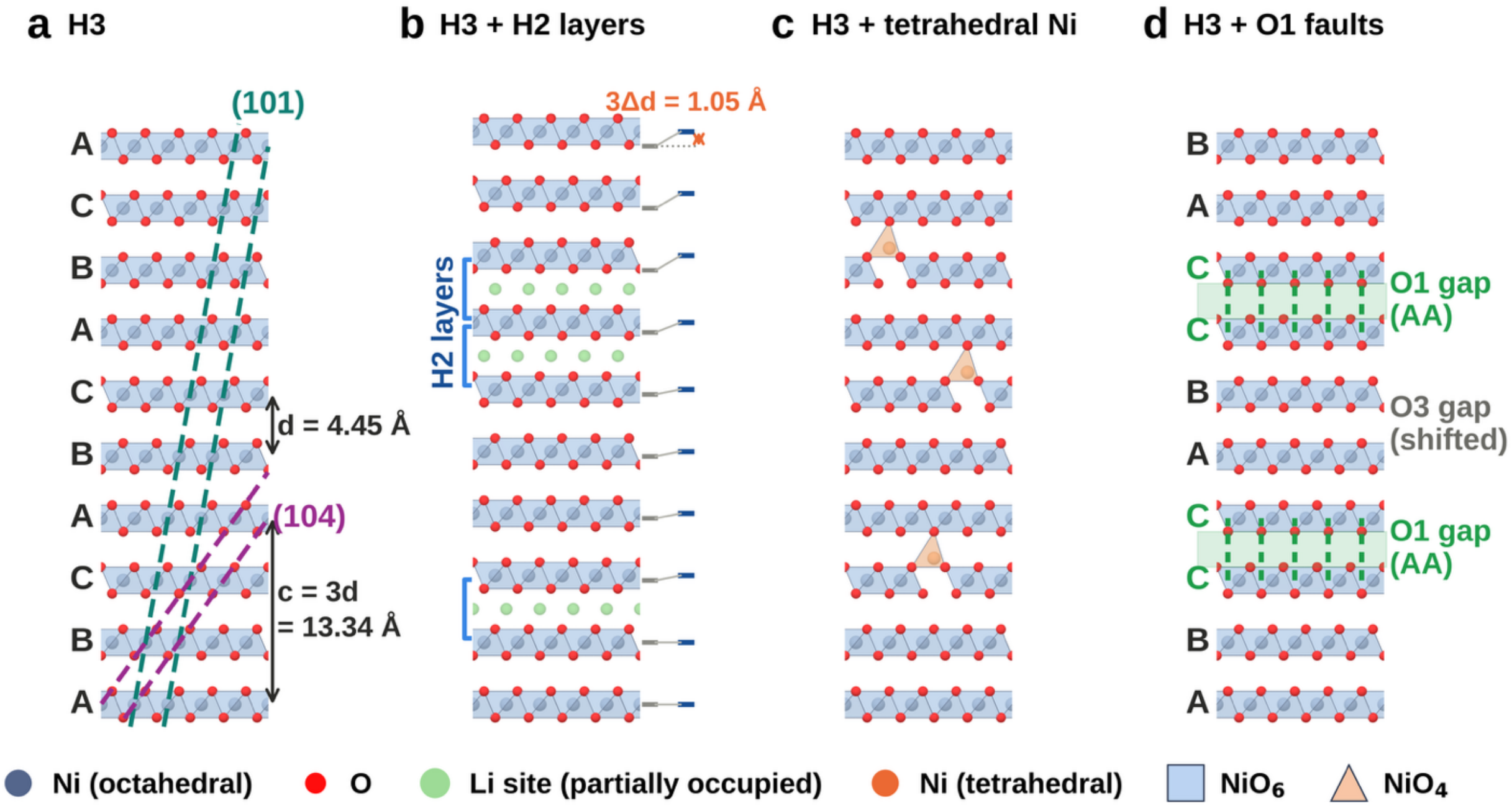

**Figure 1. Schematic illustrations of the structural models considered in this study. (a) Ordered H3. (b) H3 with interstratified H2 layers. (c) H3 with Ni occupying tetrahedral sites in the Li layers. (d) H3 with O1 stacking faults.**

# METHODS

**Supercell Construction – Supercells comprising** 3000 $NiO_2$ slabs were constructed by repeating the H3 unit cell 1000 times along the c-axis. The unit-cell geometry was obtained by relaxing $NiO_2$ using the Strongly Constrained and Appropriately Normed (SCAN) functional (a = 2.773 Å, c = 13.345 Å, and Ni–O plane separation $z_0$ = 0.945 Å) [9].

For the interstratification model, H2 layers were introduced by increasing selected interlayer spacings by $\Delta d = 0.35$ Å. Li atoms were omitted from the idealized simulations given their weak contribution to X-ray scattering. H2 layers were either randomly distributed or grouped into blocks whose thicknesses followed a Gaussian distribution. H2 blocks are themselves randomly distributed within the sequence of H3 layers.

For the tetrahedral Ni model, a fraction $t$ of Ni was redistributed from octahedral sites within the $NiO_2$ slabs to the two face-sharing tetrahedral sites in the adjacent interlayer space, with equal occupancy ($t/2$) at each site. $t$ was varied from 0 to 20%.

For the O1 stacking-fault model, selected interlayer gaps were converted from O3 to O1 stacking by laterally translating all subsequent $NiO_2$ slabs to produce local AA stacking. [10,11] The interlayer spacing was kept unchanged to isolate the effect of the stacking sequence. We further verified that introducing a local interlayer contraction of 0.082 Å, as reported by Bautista Quisbert et al., has little effect on the calculated peak-height and integral-breadth ratios (Figure S1).

**Simulation of Powder XRD Patterns** – Because each layer extends indefinitely periodically in-plane, scattering is confined to reciprocal-lattice rods parallel to c*, passing through the in-plane reciprocal-lattice points. At each point along a rod, the scattering amplitude is calculated by coherently summing the contributions from all layers. Since the $NiO_2$ slabs are structurally identical, their common structure factor can be factored out of the summation:

$$S_{hk}(Q_z) = F_{hk}(Q) \sum_{n=0}^{N-1} \exp\left[i(2\pi(hX_n + kY_n) + Q_z Z_n)\right],$$

where $N$ is the number of slabs, $h, k$ are discrete points in the a*-b* plane, $Q_z$ lies on a rod along c*, and $Z_n$ is the distance relative to the $n = 0$ layer. The single slab structure factor is given by

$$F_{hk}(Q) = \sum_{j} f_j(Q) \exp\left[i\left(2\pi\left(hx_j + ky_j\right) + Q_z z_j\right)\right]$$

where the sum runs over the three atoms of the $NiO_2$ slab and $f_j(Q)$ are the Cromer-Mann coefficients for atom $j$. The powder pattern is the average of $|S_{hk}|^2$ over a sphere of radius $Q$. In practice, each rod was sampled at uniform steps in $Q_z$, and each point was assigned to its $2\theta$ bin through $Q = 4\pi sin\theta/\lambda$ and divided by $4\pi Q^2$.

**Simulations of idealized structures –** Powder XRD patterns were calculated for Cu Kα radiation with the polarization factor $(1 + \cos^2(2\theta))/2$ and convolved with area-normalized pseudo-Voigt profiles ($\eta = 0.5$). Instrumental broadening was represented by full widths at half maximum (FWHMs) of either 0.005°, 0.02° or 0.10°.

**Simulations for comparison with experiments –** For direct comparison with synchrotron X-ray diffraction data collected by Nguyen et al. [5] at 11-BM at the Argonne Photon Source (APS), Argonne National Laboratory, the simulations used the experimental wavelength (0.459053 Å). c-lattice parameters were set to $c_{H2}$ = 14.436 Å, from the position of the (003) reflection in the 4.1 V pattern, and $c_{H3}$ = 13.405 Å. This value of $c_{H3}$ is consistent with the average c-parameter (13.417 Å) reported upon charge to 5 V [3], and with the position of the (003) reflection in the pattern obtained on charge to 4.3 V once the shift from interstratified H2 layers is included (Note S1, Figure S2), resulting in an increase in d-spacing $\Delta d$ = 0.344 Å. The Li sites in H2 layers were assigned an average occupancy of 0.25. An average Ni occupancy of 0.0173 was included at the octahedral sites in all interlayer gaps, as refined from pristine LNO. Each simulated profile was convolved with a pseudo-Voigt function whose FWHM and mixing parameter were obtained by fitting the corresponding reflection in the experimental pattern obtained on pristine LNO, so that the simulations reproduce both the instrumental broadening and the broadening intrinsic to the pristine sample. The fitted FWHMs were 0.0126°, 0.0176° and 0.0239° with corresponding mixing parameters ($\eta$) of 0.53, 0.43 and 0.41 for the (003), (101) and (104) reflections, respectively.

**Experimental data and analysis –** Synchrotron XRD patterns of pristine LNO, and *ex situ* samples extracted from cells charged to 4.1 V and 4.3 V during the first cycle, and at 4.3 V during the $10^{th}$ and $50^{th}$ cycle were obtained from the measurements previously reported by Nguyen et al. [5] A Chebyshev polynomial plus a scaled Kapton capillary pattern was subtracted as background. The peak height h was obtained from the smoothed profile, and the integral breadth was calculated from $\beta = A/h$, where A is the integrated peak intensity. For patterns containing both H2 and H3 phases, their contributions were deconvolved by fitting a pseudo-Voigt function to each phase. Because the H2 (006) reflection nearly coincides with the H3 (101) reflection, its integrated intensity was constrained during profile fitting using the H2 (003) integrated intensity and the ratio $A_{006}/A_{003} = 0.057$ calculated from the pure H2 phase. The H2 (101) reflection appears as a resolved shoulder of the H3 (101) peak and was fitted as a separate component. Thermal displacements were omitted from the simulations: including an isotropic Debye–Waller factor with B up to 1 $Å^2$ raises the derived H2 fractions by at most 0.9 percentage points (first cycle, random model) and by $< 0.2$ points otherwise (Figure S3), and a refinement of the pristine pattern gives $B = -0.05 \pm 0.10$ $Å^2$.

## RESULTS AND DISCUSSION

Figure 2 shows the simulated powder XRD patterns at 0.005° instrumental broadening (FWHM) for the (003), (101), and (104) peaks for an H3 supercell with (a) H2 concentrations between 0-20%, (b) tetrahedral Ni between 0-20% and (c) O1 stacking faults between 0-5%. Figure 2(a) shows that increasing the H2 fraction shifts the (003), (101) and (104) peaks to lower angles due to the increasing c-lattice parameter. Moreover, increasing the H2 fraction increases the width of the (003) and (104) peaks, while leaving the (101) peak largely unchanged. As a result, a greater fraction of H2 decreases the height of the (003) and (104) peaks significantly more than the (101) peak. This broadening reflects the increased disorder along the c-axis introduced by the H2 layers. In the perfect H3 supercell, there is unbroken periodicity along the c-axis. At certain $2\theta$ values, the scattering amplitudes for all layers are in phase, interfering constructively. However, with the addition of H2 layers in the supercell, this c-axis periodicity is broken. Because each H2 layer produces a displacement $\Delta d$, the deviation from the ideal position scales with stack size. Thus, the phase error between layers close together is small, while the error between far-apart layers is large. The accumulated phase errors reduce the correlation length of the layer positions along c, leading to peak broadening. Since the displacements occur along the c-axis, reflections with larger scattering-vector components along this direction, such as (003) and (104), are more strongly broadened than (101), giving rise to anisotropic peak broadening.

To separate the effects of cation redistribution and changes in the stacking sequence from those of interlayer-spacing disorder, the interlayer spacing is kept at the H3 value in both the tetrahedral Ni and O1 stacking-fault models. Figure 2 (b) shows that increasing the tetrahedral Ni content decreases all peak intensities without impacting the peak widths. Conversely, Figure 2 (c) shows that adding O1 stacking faults broadens the (101) and (104) peaks and decreases their heights, while leaving the (003) peak unchanged.

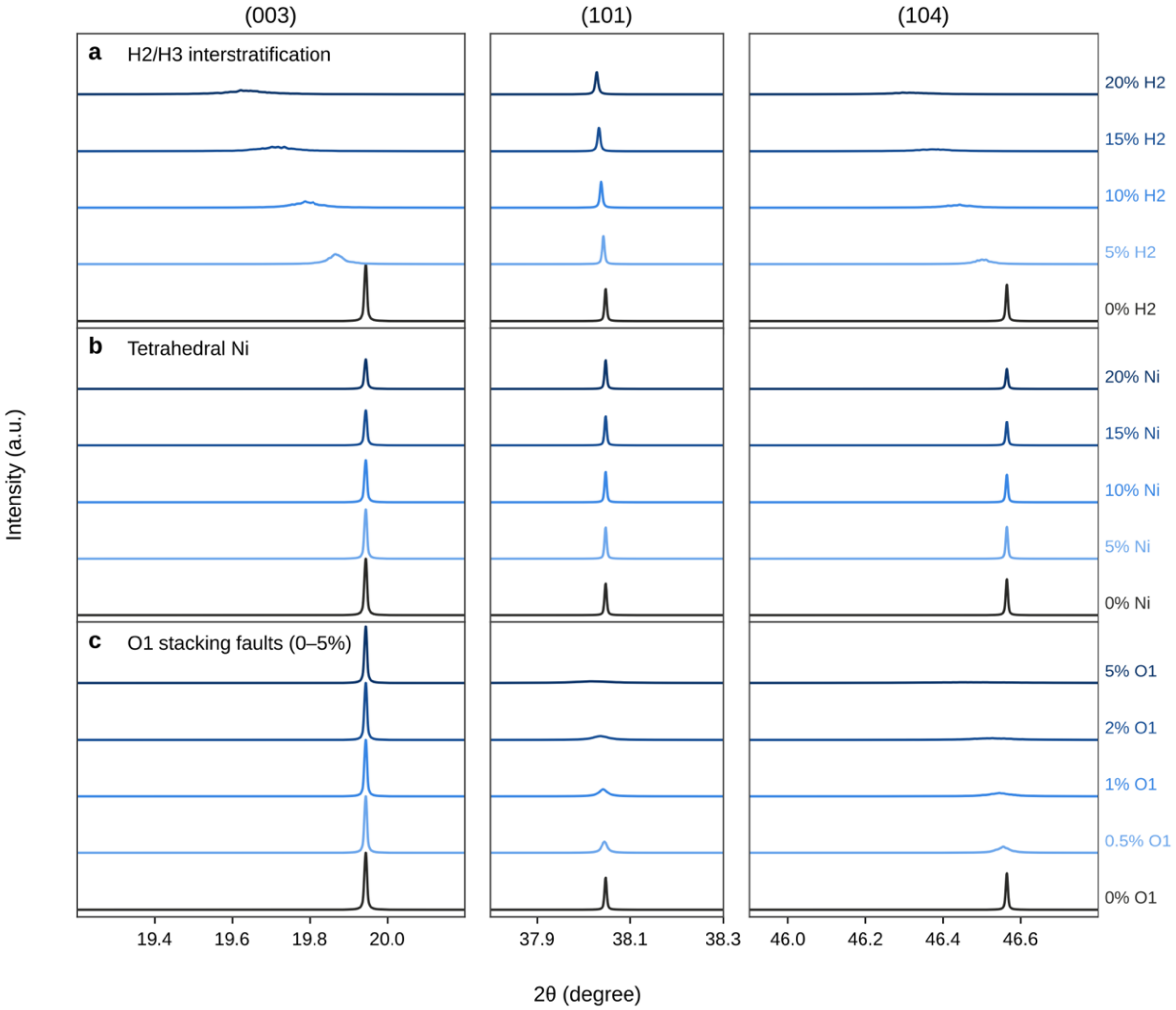

**Figure 2. Simulated XRD patterns as a function of defect fractions for (a) H2/H3 interstratification (0-20%), (b) tetrahedral Ni occupation (0-20%), and (c) O1 stacking faults (0-5%).**

To better visualize the change in peak shape with increasing defect fraction, Figure 3 (a-c) plots the absolute peak heights and Figure 3 (d-f) the integral-breadths for the (003), (101) and (104) reflections as a function of H2, tetrahedral Ni and O1 fraction. Figure 3 (d-f) show that H2 interstratification significantly broadens the (003) and (104) reflections, O1 does not broaden (003) at all but more strongly broadens the (101) and (104) reflections, and tetrahedral Ni does not broaden any reflection. Figure 3 (b) shows that for all the models considered here, the (101) peak height decreases with increasing defect fraction. Any increase in the (101) / (003) or (101) / (104) peak-height ratios must therefore be ascribed to a larger drop in the height of the (003) or (104) reflections relative to the (101) reflection.

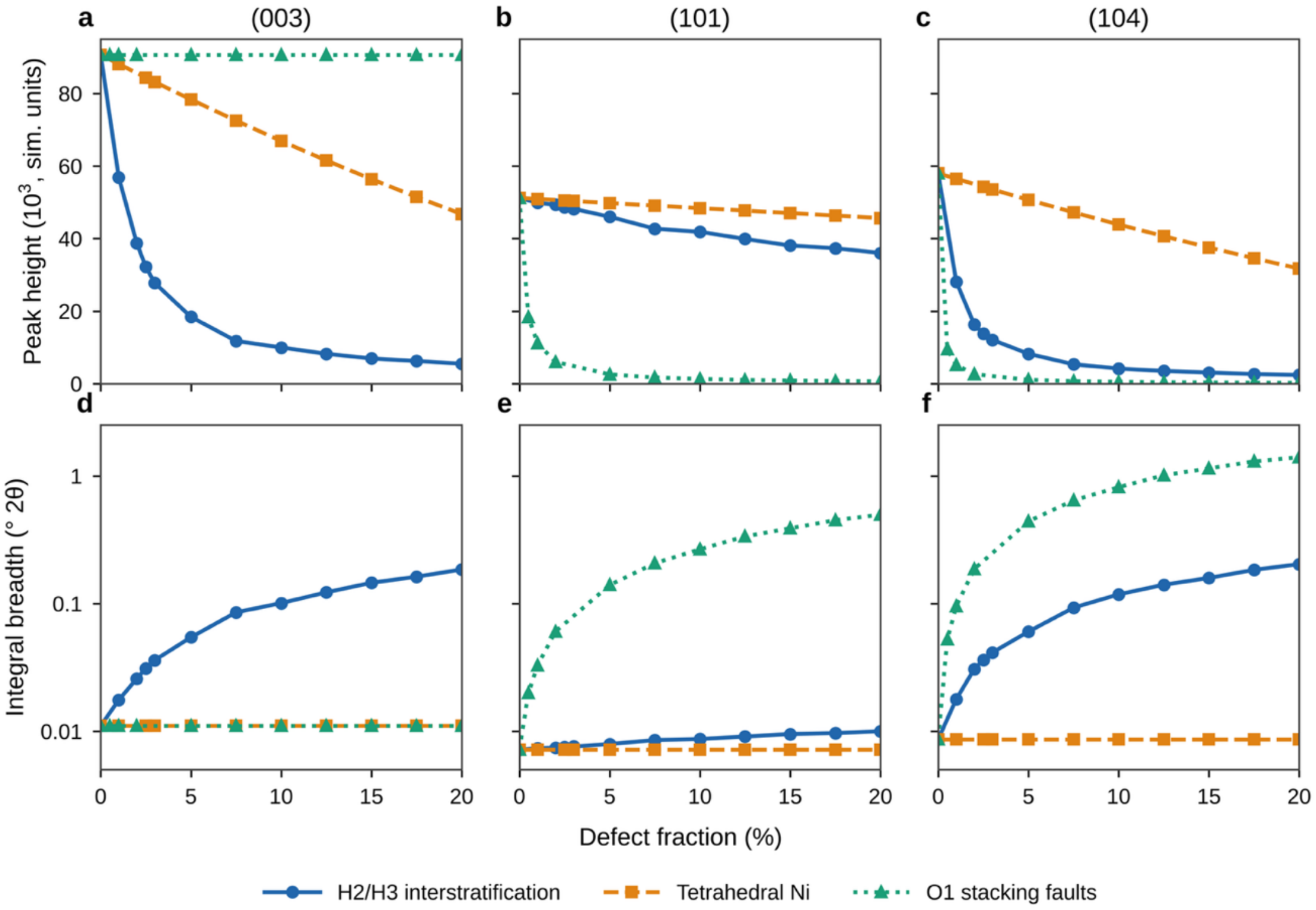

**Figure 3. Absolute peak-heights (a-c) and integral-breadths (d-f) for the (003), (101) and (104) reflections as a function of defect fraction, obtained from XRD patterns simulated at FWHM of 0.005°.**

We next examine how well the trends predicted by the three structural models capture the experimental peak ratios. For direct comparison with the experimental data, the simulations incorporate the broadening of pristine LNO (FWHM = 0.013–0.024° in $2\theta$). This broadening is substantially larger than that imposed in Figure 3, reducing the sensitivity of the peak ratios to the fraction of H2 layers or O1 stacking faults. Figure 4 shows the peak-height ratios (a-c) and integral-breadth ratios (d-f) as a function of defect fraction, with experimental ratios for LNO charged to 4.3 V in the first cycle indicated by horizontal red dashed lines.

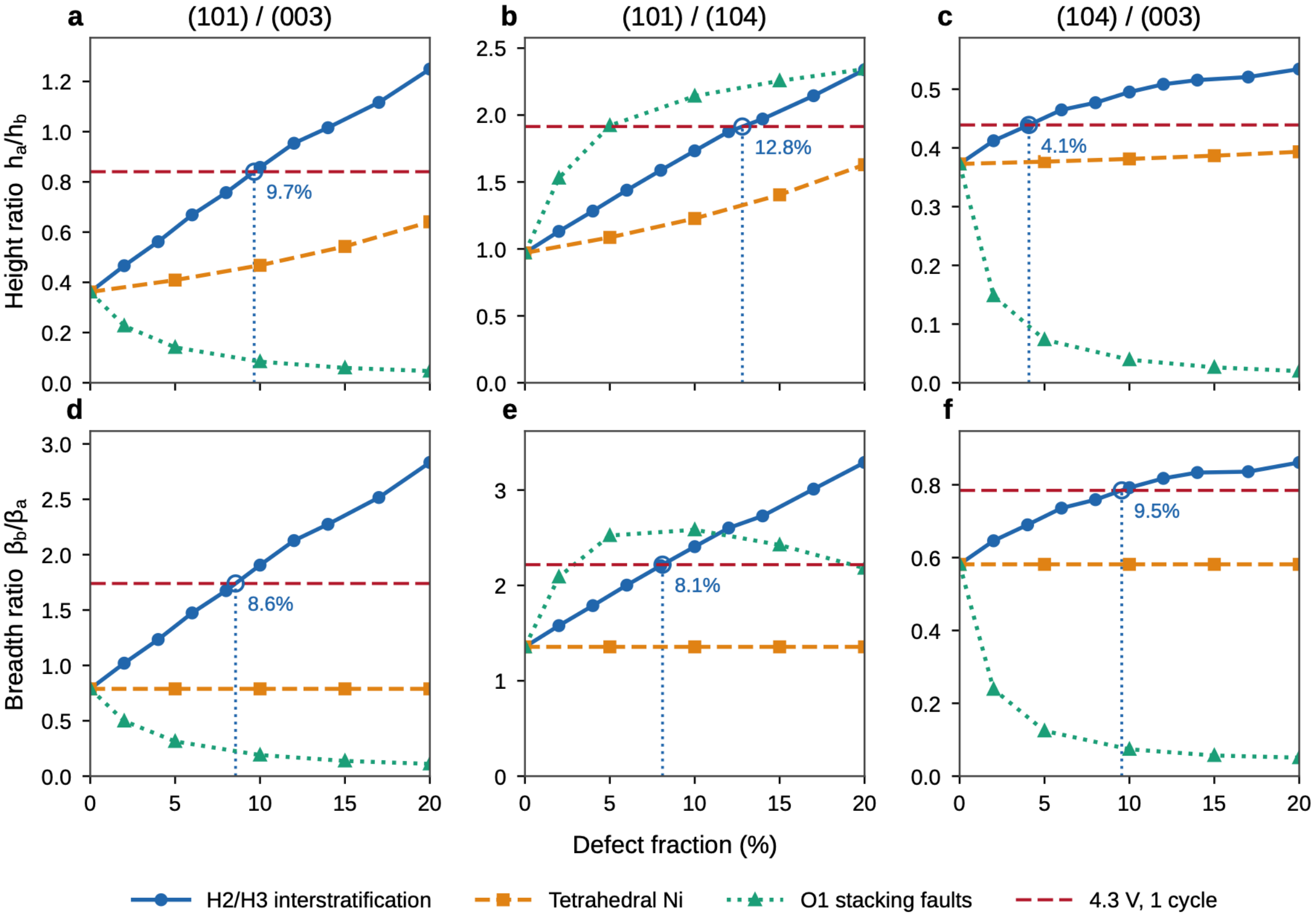

**Figure 4. Peak-height (a-c) and integral-breadth (d-f) ratios for (101) / (003), (101) / (104) and (104) / (003) reflection pairs as a function of defect fraction. Horizontal red lines indicate the experimental ratios for LNO charged to 4.3 V in the first cycle. Vertical lines indicate the H2 fractions at which the H2/H3 interstratification model matches the experimental values.**

The H2/H3 interstratification model captures the experimentally observed trends in all six peak ratios.. The experimental peak-height ratios are reproduced at H2 fractions between 4.1% and 12.8%, while the integral-breadth ratios yield a narrower range of 8.1–9.5%. Assuming a Li occupancy of 25% in the H2 layers, the inferred H2 fractions correspond to a residual Li content of 0.010–0.032 per formula unit. This range is reasonable given the total residual Li content of 0.03 reported by Nguyen et al. [5] and the fact that a small amount of Li may also remain in the H3 layers. The model also reproduces the experimental ratios at 4.1 V with H2 fractions between 96.3% and 99.9% (Figure S4), consistent with the predominance of the H2 phase at this state of charge.

In contrast, the O1 stacking-fault model predicts trends opposite to those observed experimentally. The (101)/(003) and (104)/(003) peak-height ratios, as well as the $\beta_{003}/\beta_{101}$ and $\beta_{003}/\beta_{104}$ integral-breadth ratios, decrease with increasing O1 fraction, opposite to the trends required to reproduce the experimental ratios. This is because O1 stacking faults broaden and suppresse the (101) and (104) reflections while leaving the (003) reflection largely unaffected. These discrepancies cannot be resolved by adjusting the O1 stacking-fault fraction. Accounting for the local interlayer contraction at O1 stacking faults does not alter these trends (Figure S1). This can be understood from the much smaller change in interlayer spacing associated with O1 stacking faults (−0.082 Å, estimated from Ref. [6]) compared with that associated with H2 interstratification (+0.344 Å), both relative to H3.

Increasing the tetrahedral Ni occupancy changes the peak-height ratios but has no appreciable effect on the integral-breadth ratios. Even at a tetrahedral Ni occupancy of 20%, the model does not fully reproduce the experimental peak-height ratios. These results suggest that tetrahedral Ni occupation alone is insufficient to explain the anomalous diffraction peak profiles.

Among the three structural models considered here, only the H2/H3 interstratification model consistently captures the experimental changes in both the peak-height and integral-breadth ratios. The anomalous peak-height ratios can therefore be explained without invoking tetrahedral Ni occupation or O1 stacking faults.

The peak positions provide an additional constraint on the fraction of O1 stacking faults. Zhang et al. introduced the z factor as a measure of the deviation from ideal O3 stacking:

$$z = \frac{\frac{\sqrt{3}}{2} a \, d_{10l}}{c_1 \sqrt{\frac{3}{4} a^2 - d_{10l}^2}}$$

where $a = \frac{\lambda}{\sin \theta_{110}}$, $c_1 = \frac{\lambda}{2 \sin \theta_{003}}$, and $d_{10l} = \frac{\lambda}{2 \sin \theta_{10l}}$. [7] For ideal O3 stacking, $z = 0.75$, irrespective of changes in interlayer spacing associated with variations in Li occupancy. Zhang et al. found that $z$ remains approximately constant throughout the H2-H3 transition in LNO, indicating the absence of significant O1 stacking faults. [7] Figure 5 shows the $z$ factors for the three structural models, alongside the experimental values for *ex situ* samples charged to 4.3 V during the first and tenth cycles. Introducing O1 stacking faults shifts the (104) reflection while leaving (003) fixed, resulting in a nearly linear increase in z of approximately 0.0009 per 1% O1 stacking faults. Accounting for the local interlayer contraction at O1 stacking faults further increases the sensitivity of z to the O1 fraction (Figure S1). In contrast, both H2 interstratification and tetrahedral Ni have negligible effects on z. The experimental z values for the two 4.3 V samples are 0.7505 and 0.7504 during the first and tenth cycle, respectively, both close to the ideal O3 value. For comparison, the pristine and 4.1 V samples on first charge yield z values of 0.7499 and 0.7497, respectively. Within the precision of the analysis, the experimental z values at 4.3 V constrain the O1 stacking-fault fraction to approximately 1% or less. Together with the peak-height and integral-breadth ratios in Figure 4, these results indicate that O1 stacking faults do not contribute significantly to the anomalous diffraction peak profiles of LNO at 4.3 V.

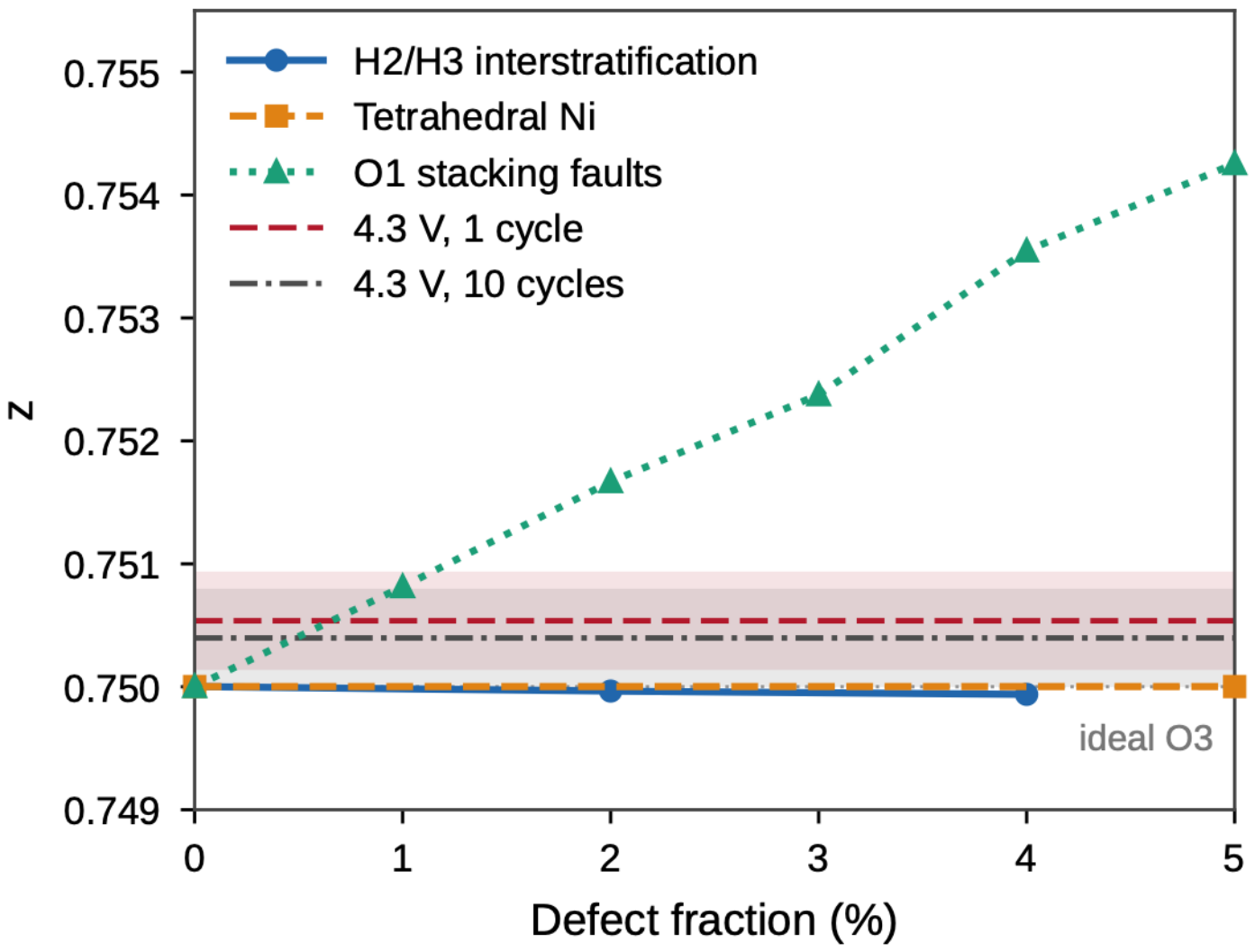

**Figure 5. Calculated z factor as a function of defect fraction. Horizontal lines indicate the experimental z factors for *ex situ* LNO samples charged to 4.3 V during the first (red) and tenth (grey) cycle. Shaded bands show the estimated uncertainty (±0.0004) in the experimental values, determined by varying the fitting window (±0.015–0.06 $Å^{-1}$) and fitting each H3 reflection with and without an adjacent H2 component.**

To distinguish the effects of anisotropic peak broadening from changes in the structure factors, we compare the predicted changes in the peak ratios induced by introducing H2 layers with those observed experimentally during the first charge process. Figure 6 shows the peak-height, integrated-intensity, and integral-breadth ratios of the (101) and (003) reflections for pristine LNO and LNO charged to 4.3 V, alongside the corresponding simulation results. Since an ordered H3 structure free of interlayer-spacing disorder is not readily accessible experimentally, we use pristine LNO as the experimental reference. This choice is justified by the nearly identical calculated (101)/(003) integrated-intensity ratios for ordered H1 and H3 (0.46 and 0.45, respectively), owing to their similar $NiO_2$ slab structures and the weak scattering contribution from Li.

The simulated ordered H1 structure reproduces all three experimental ratios of pristine LNO, providing a reference for assessing their evolution upon delithiation. Experimentally, the (101)/(003) peak-height ratio more than doubles from 0.38 to 0.84 upon charging, while the corresponding integrated-intensity ratio remains unchanged at 0.49. This increase in the peak-height ratio is therefore attributable to the preferential broadening of the (003) reflection, as reflected by the increase in the (003)/(101) integral-breadth ratio from 0.77 to 1.74. Introducing 9% interstratified H2 layers into the ordered H3 structure captures both the substantial increases in the peak-height and integral-breadth ratios and the nearly unchanged integrated-intensity ratio. Further evidence supporting the H2/H3 interstratification model is provided by the peak ratios involving the (104) reflection (Figure S5). Unlike the (101)/(003) integrated-intensity ratio, these integrated-intensity ratios change substantially upon delithiation. The observed trends are already captured by the ordered H1 and H3 structures, reflecting changes in the $NiO_2$ slab thickness and interlayer spacing upon charging. Introducing interstratified H2 layers preserves these changes in the integrated-intensity ratios while bringing the integral-breadth and peak-height ratios into much closer agreement with the experimental values. Taken together, these results demonstrate that the H2/H3 interstratification model reproduces not only the anomalous peak-height ratios but also the distinct evolution of the integrated-intensity ratios upon delithiation.

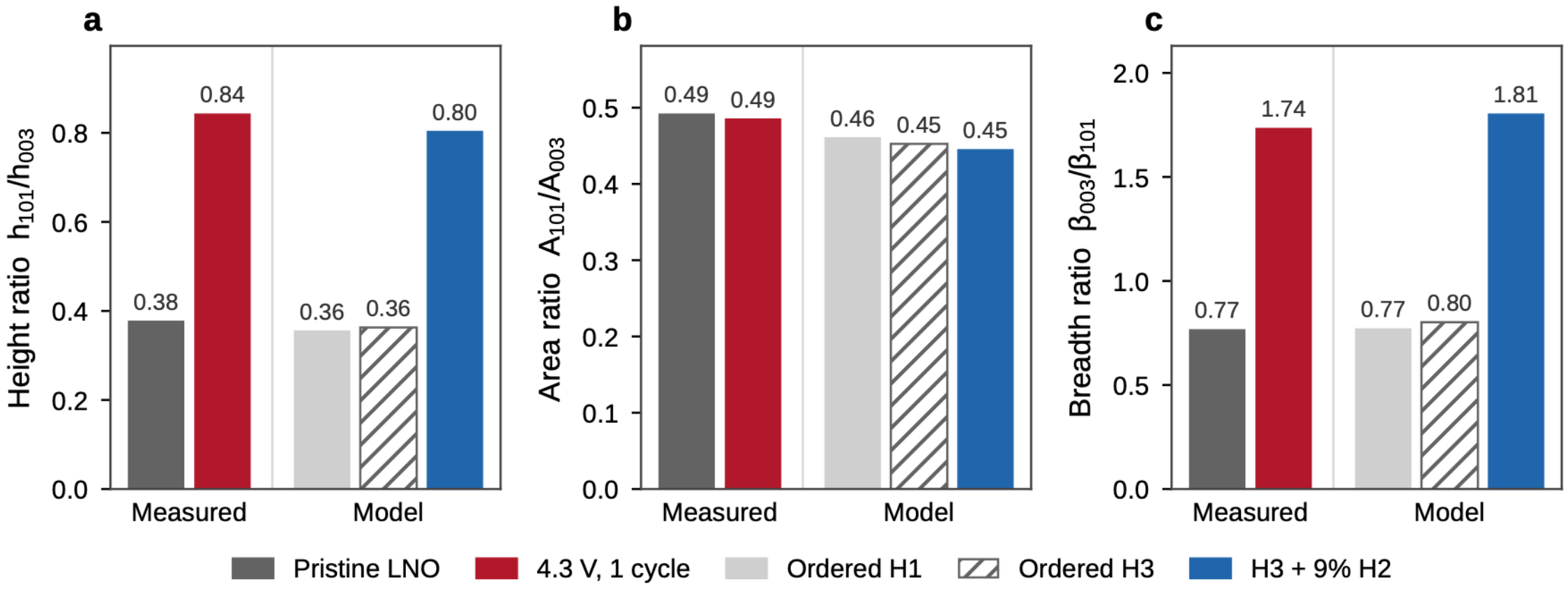

**Figure 6. Comparison of experimental and simulated changes in the (a) peak-height, (b) integrated-intensity and (c) integral-breadth peak ratios between (101) and (003) reflections upon charging. Experimental data are for pristine LNO and LNO charged to 4.3 V during the first cycle, while simulations consider pure H1, pure H3, and H3 with 9% interstratified H2 layers.**

Having established that the anomalous peak-height ratios arise from anisotropic peak broadening, we further examine their sensitivity to instrumental broadening (Figures S6 and S7). In the presence of interstratified H2 layers, the (003) peak is considerably broader than the (101) peak. Instrumental broadening therefore produces a larger fractional increase in the width of the (101) peak and, since the integrated intensity is conserved, a larger fractional decrease in its height. This reduces the sensitivity of the (101)/(003) peak-height ratio to H2 interstratification. Figure 7 illustrates this effect for instrumental FWHMs of 0.005°, 0.02°, and 0.10°. At an H2 fraction of 10%, the peak-height ratio increases by a factor of 7.4 relative to ordered H3 for an instrumental FWHM of 0.005°, but only by a factor of 1.6 for 0.10°.

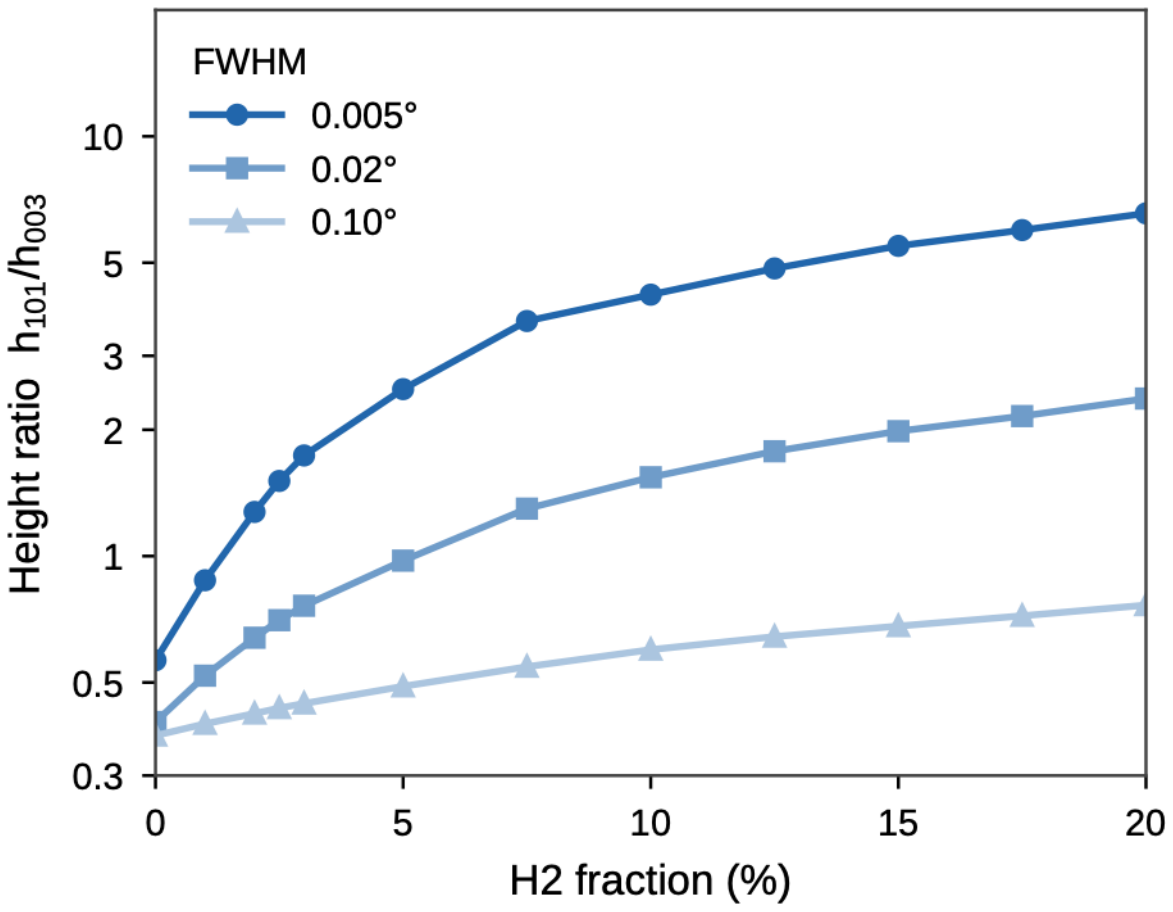

**Figure 7. (101) / (003) peak-height ratios as a function of interstratified H2 fraction, calculated with instrumental broadening (FWHM) of 0.005°, 0.02° and 0.10°.**

The sensitivity of the peak-height ratios to instrumental resolution may explain why the anomalous peak-height ratios are less apparent in laboratory XRD measurements. Indeed, the changes in the relative heights of the (101), (003), and (104) peaks at high SOCs are less pronounced in the laboratory XRD patterns of Li et al. than in the synchrotron XRD patterns of Ikeda et al. and Juelsholt et al. [3,4,12]

Although the H2/H3 interstratification model captures the characteristic changes in the diffraction peak profiles, the H2 fractions inferred from individual peak ratios in Figure 4 are not entirely consistent. This suggests that the diffraction peak profiles may depend not only on the fraction of residual H2 layers but also on their spatial distribution. Previous atomic-resolution electron microscopy studies have revealed substantial spatial variations in both the thickness and degree of surface densification in LNO and other Ni-rich layered oxides. [13–15] Such spatially heterogeneous surface densification may hinder Li extraction from several adjacent layers, leading to the clustering of residual H2 layers. Effective Li–Li attractions between adjacent layers may further favor such clustering. [16] To examine the diffraction signatures of clustering, we extend our model to consider clustered distributions of H2 layers and compare the calculated peak ratios with experimental data during the first and tenth cycles.

Figure 8 compares the peak-height and integral-breadth ratios calculated for random and clustered distributions of H2 layers with the experimental values during the first and tenth cycles. After ten cycles, about 44% of the layers in the 4.3 V sample belong to a separate H2 phase, giving rise to distinct diffraction peaks (Figure S8). These larger H2 domains must be distinguished from the H2 layers interstratified within H3 domains. We separated the contributions from these two phases by profile fitting, and the experimental ratios in Figure 8 are those of the H3 peaks alone. Accordingly, the H2 fractions derived from these ratios represent the interstratified H2 layers within the H3 phase.

Clustering enhances the sensitivity of the diffraction peak ratios to the H2 fraction and reduces the spread of H2 fractions inferred from individual peak ratios. The effect becomes particularly evident after ten cycles. The H2 fractions inferred using the random H2 model span a range of values, with some experimental ratios requiring H2 fractions approaching or exceeding 20%. In contrast, the clustered H2 model with a mean block length of four layers and a standard deviation of one layer reproduces all the experimental ratios within a much narrower range of H2 fractions (2.1–5.6%), as indicated by the shaded region in Figure 8. The clustered model also captures the evolution of the experimental peak ratios from the first to the tenth cycle with a relatively modest increase in the interstratified H2 fraction. These results suggest that H2 layers tend to cluster together rather than being completely randomly distributed, consistent with the physical mechanisms discussed above. However, different combinations of the mean and standard deviation of the H2 block length yield comparable agreement with the experimental peak ratios (Figure S9). The diffraction data therefore support the clustering of residual H2 layers but do not uniquely determine their block-length distribution.

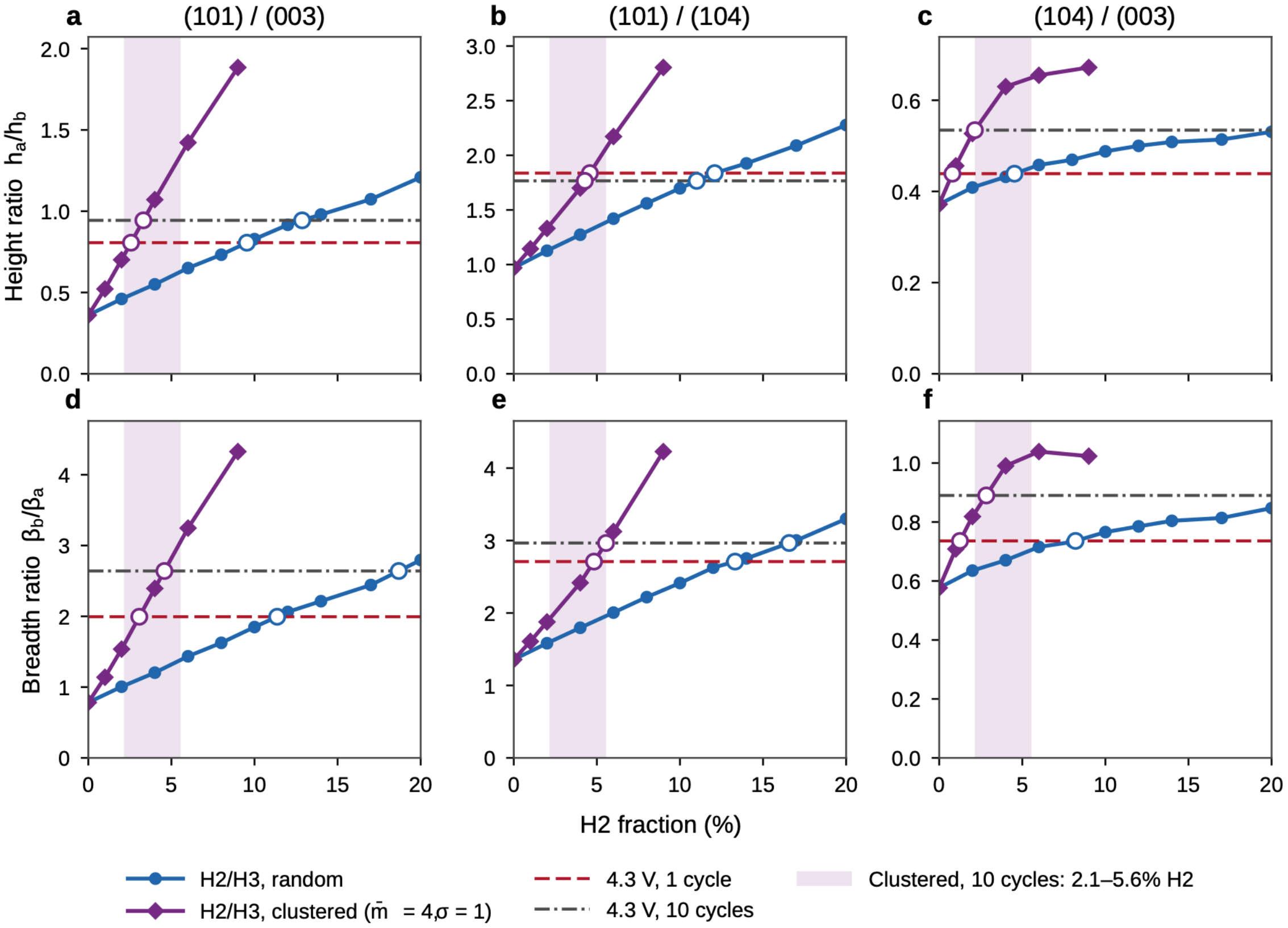

**Figure 8. Peak-height (a–c) and integral-breadth (d–f) ratios as a function of H2 fraction for random and clustered H2 distributions. The clustered model uses a mean block length of four layers and a standard deviation of one layer. Horizontal lines indicate the experimental ratios at 4.3 V during the first and tenth cycles. Open circles mark the intersections between simulated and experimental ratios. The shaded region indicates the range of H2 fractions inferred from the tenth-cycle data using the clustered model.**

The peak-height and integral-breadth ratios generally indicate an increase in the interstratified H2 fraction with cycling, with only the (101)/(104) peak-height ratio deviating from this trend. This is consistent with the progressive kinetic trapping of Li observed experimentally by Bautista Quisbert et al. [6] and described mechanistically by Xiao. [9] After 50 cycles, however, Li extraction is so severely hindered that the structure remains in the monoclinic phase even at 4.3 V, with no detectable H2 or H3 reflections. [5] The disappearance of the anomalous diffraction features thus reflects more severe kinetic hindrance rather than structural recovery. The H2/H3 interstratification analysis is no longer applicable at this stage of degradation.

## CONCLUSION

In this study, we demonstrate that the interstratification of residual H2 layers within the H3 structure accounts for the anomalous peak-height ratios and anisotropic peak broadening of LNO at high states of charge. The increase in the experimental (101)/(003) peak-height ratio upon charging is accompanied by a nearly unchanged integrated-intensity ratio, consistent with interlayer-spacing disorder rather than cation redistribution. In contrast, tetrahedral Ni occupation increases the integrated-intensity ratio without reproducing the observed peak broadening, while O1 stacking faults predict qualitatively incorrect changes in the peak-height and integral-breadth ratios involving the (003) reflection. Analysis of the diffraction peak positions further constrains the O1 stacking-fault fraction to approximately 1% or less. H2/H3 interstratification thus provides a unified structural explanation for the anomalous diffraction features, and a microscopic picture of the anisotropic atomic displacements and peak broadening previously described using phenomenological refinement parameters. The sensitivity of the peak-height ratios to instrumental resolution also explains why these features are less apparent in laboratory XRD measurements.

The H2/H3 interstratification model further provides insight into the structural evolution of LNO during cycling. A random distribution of residual H2 layers reproduces the experimental peak ratios after the first charge but cannot adequately describe those after ten cycles. Accounting for the clustering of residual H2 layers substantially improves the consistency of the inferred H2 fractions. The increase in the interstratified H2 fraction during cycling, together with the emergence of larger H2 domains, is consistent with progressive kinetic Li trapping associated with surface densification.

# Supporting Information

# Anomalous Diffraction in Highly Delithiated $LiNiO_2$: Evidence for H2/H3 Interstratification

Ian Monchesky[1], Ashlea Patterson[2,3], Raphaële Clément[2,3,4], Penghao Xiao[1,*]

[1]Department of Physics and Atmospheric Science, Dalhousie University, Halifax, NS, B3H 4R2, Canada

[2]Materials Department, University of California, Santa Barbara, CA 93106, USA

[3]Materials Research Laboratory, University of California, Santa Barbara, CA 93106, USA

[4]Max Planck Institute for Solid State Research, 70569, Stuttgart, Germany

## CONTENTS

# METHODS DETAILS

**Note S1. Interlayer spacings used for comparison with the 11-BM data –** The H2 interlayer spacing was taken from the 003 position of the 4.1 V pattern, which is essentially single-phase H2: $c_{H2} = 14.436$ Å. No single-phase H3 pattern was available, so the H3 spacing $c_{H3} = 13.405$ Å was assumed. Interstratified H2 layers shift the 003 reflection, and in the simulations the apparent lattice parameter varies linearly with H2 fraction $x$ (Figure S2): $c_{obs} = (1 - \alpha x)c_{H3} + \alpha x \, c_{H2}$, with $\alpha = 0.98$.

At the H2 fraction derived from the peak-breadth ratios ($x = 8.7\%$), the model gives $c = 13.493$ Å, within 0.02% of the measured 4.3 V value (13.495 Å). The peak breadths and the peak position of the 4.3 V pattern therefore give consistent H2 fractions for this choice of $c_{H3}$. The value also agrees within 0.1% with $c = 13.417$ Å reported for LNO charged to 5 V by Juelsholt et al., which is independent of the present model. Choosing $c_{H3} = 13.407$ Å would reproduce the measured 003 position exactly; this would change $\Delta d$ by less than 0.001 Å and the derived H2 fractions by less than 0.05 percentage points.

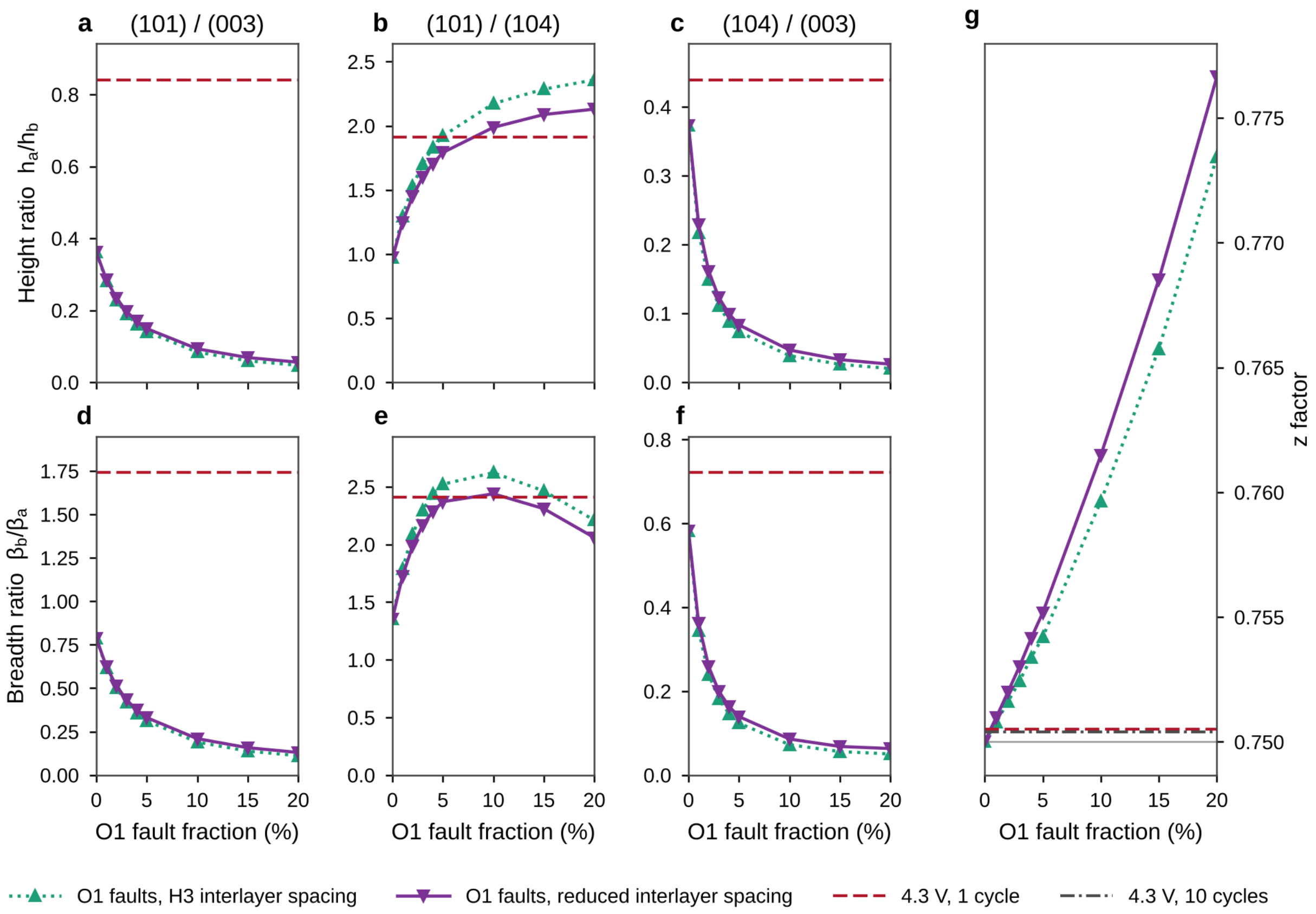

**Figure S1. O1 stacking faults with a contracted interlayer spacing. (a–c) Peak-height ratios $h_a/h_b$ and (d–f) peak-breadth ratios $β_b/β_a$ for the (101)/(003), (101)/(104) and (104)/(003) pairs, and (g) z factor, as a function of O1 stacking-fault fraction, simulated under the 11-BM conditions. The interlayer spacing at each O1 fault is either kept at the H3 value (dotted) or reduced by 0.082 Å (solid), the difference between the O3 and O1 interlayer spacings reported by Bautista Quisbert et al. (4.447 and 4.365 Å). Dashed lines: LNO charged to 4.3 V in the first cycle (red) and after 10 cycles (grey). The grey line in g marks ideal O3 stacking ($z = 0.75$). The contraction changes the ratios by less than about 10% without changing their trends: the (101)/(003) and (104)/(003) ratios still decrease with O1 fraction, opposite to experiment. It increases the slope of z from about 0.0008 to 0.0010 per 1% O1, so the measured z values limit the O1 fraction to about 0.5% or less.**

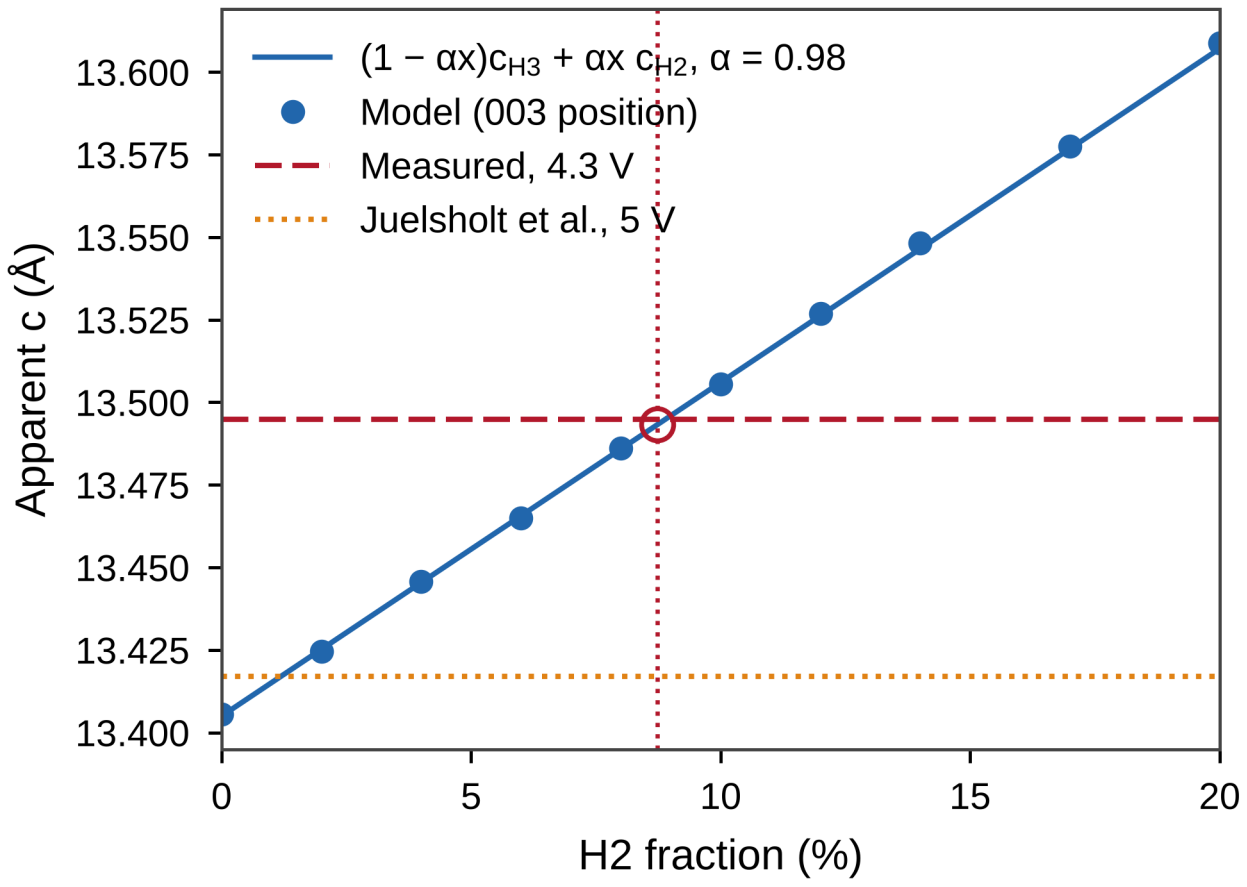

**Figure S2. Apparent c-lattice parameter versus H2 fraction. Apparent c-lattice parameter obtained from the simulated 003 position (points) as a function of H2 fraction, for $c_{H3}$ = 13.405 Å (assumed) and $c_{H2}$ = 14.436 Å (measured at 4.1 V), with the linear relation $c_{obs} = (1 − αx)c_{H3} + αx c_{H2}$, α = 0.98 (line). At the H2 fraction derived from the peak-breadth ratios (8.7%, dotted), the model gives c = 13.493 Å, within 0.02% of the measured 4.3 V value (dashed, 13.495 Å). The value reported by Juelsholt et al. at 5 V (13.417 Å) is shown for comparison.**

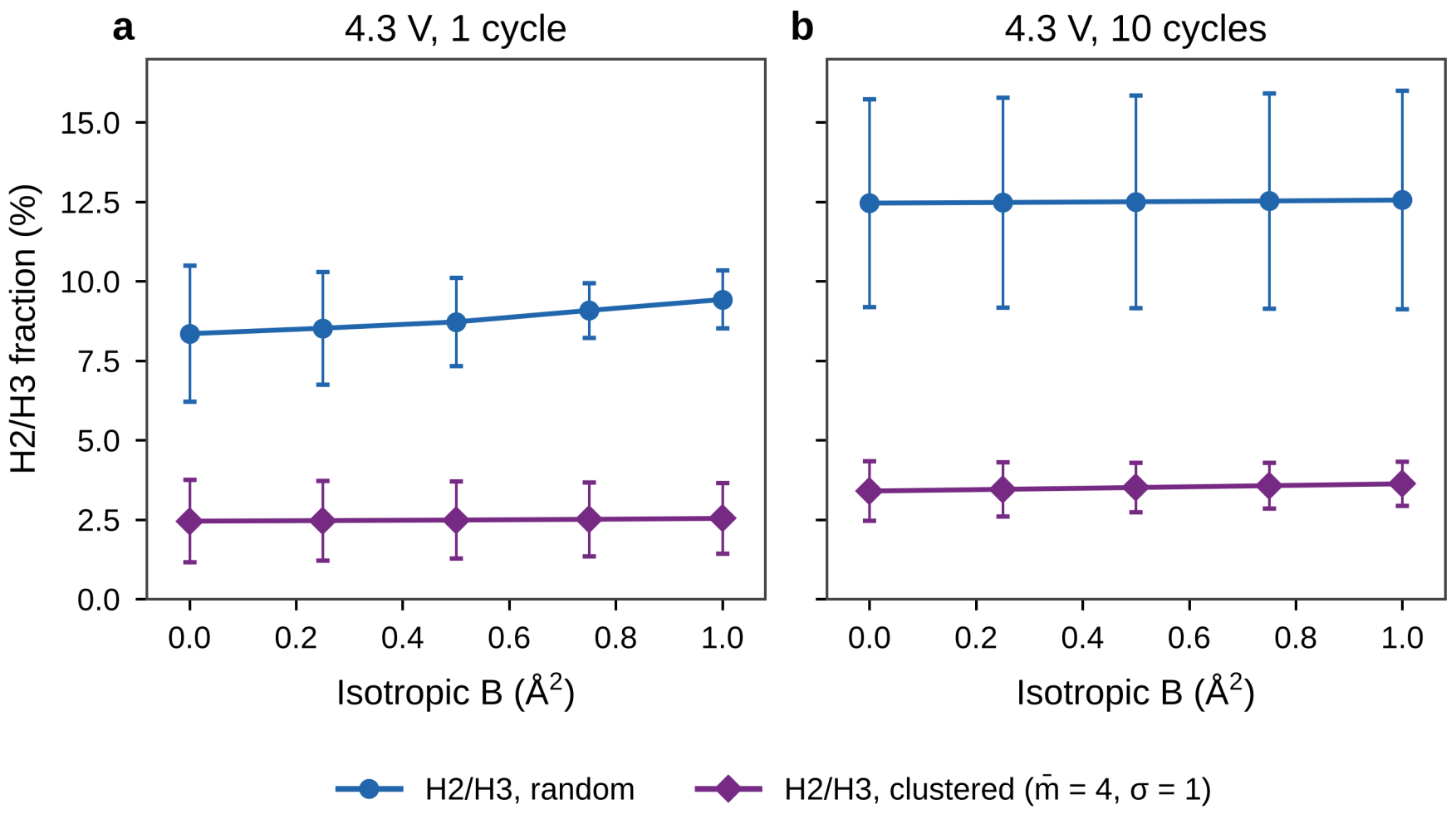

**Figure S3. Sensitivity of the derived H2 fractions to a Debye–Waller factor. Mean ± s.d. of the H2 fractions matching the six height and breadth ratios of the H3 component of the 4.3 V data after (a) 1 and (b) 10 cycles, for random and clustered ($\bar{m} = 4$, $\sigma = 1$) H2/H3 interstratification, as a function of an isotropic B applied to the model heights. B up to 1 $Å^2$ raises the first-cycle random H2 fraction by 0.9 percentage points (9.8% to 10.7%) and changes the others by ≤0.2 points. A refinement of the pristine pattern gives $B \approx 0$ ($B_{Ni} = -0.05 \pm 0.10$ $Å^2$), so $B = 1$ $Å^2$ is a generous upper bound.**

# COMPARISON WITH THE 11-BM DATA

Figures S4 and S5 use the 11-BM conditions described in the Methods.

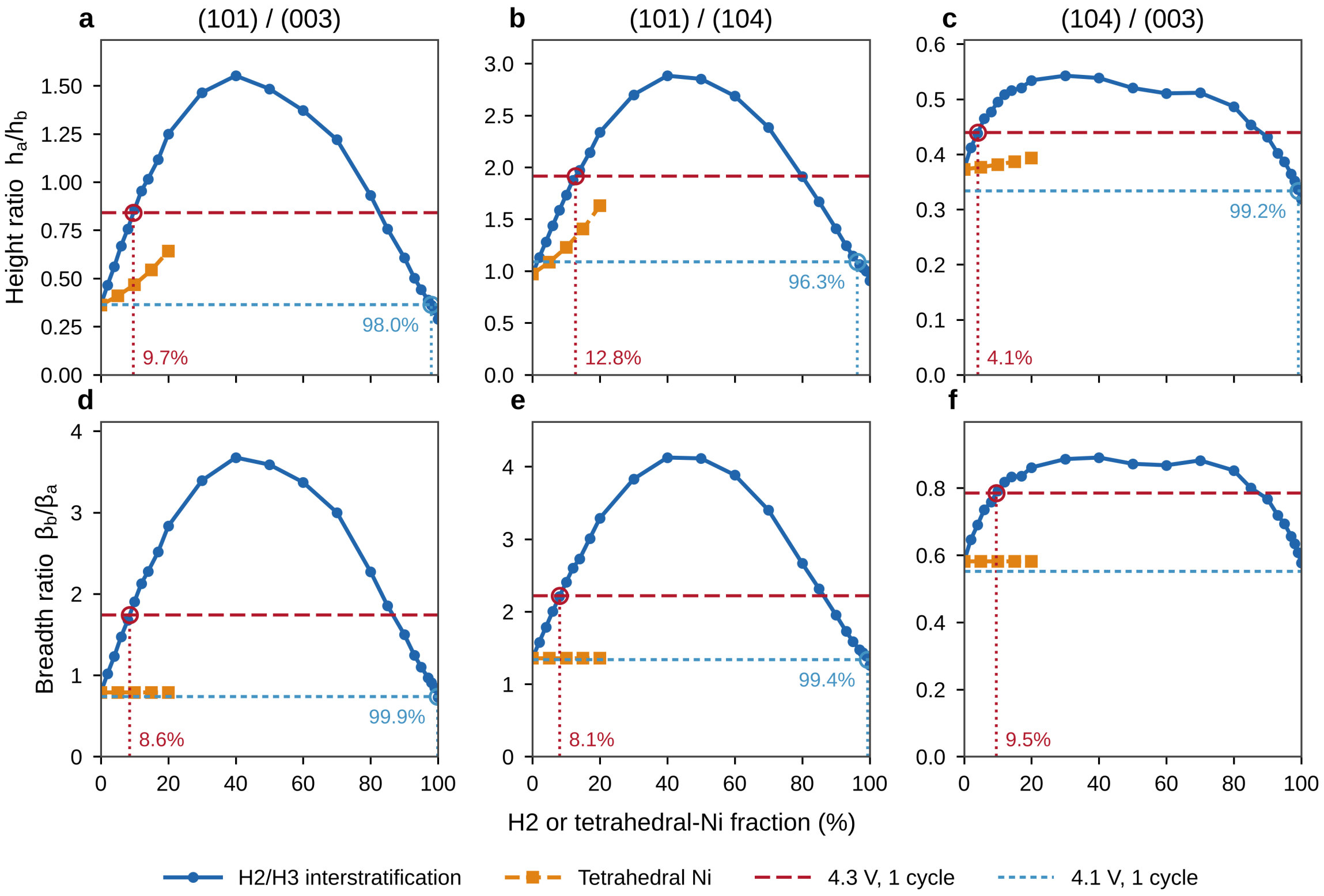

**Figure S4. H2/H3 interstratification over 0–100% compared with the 4.1 V and 4.3 V data. (a–c) Height and (d–f) breadth ratios with LNO charged to 4.3 V and 4.1 V (first cycle). Circles mark the crossings. The 4.1 V ratios are reproduced at 96.3–99.9% H2. The H2 spacing was taken from the 4.1 V 003 position; the ratios were not adjusted.**

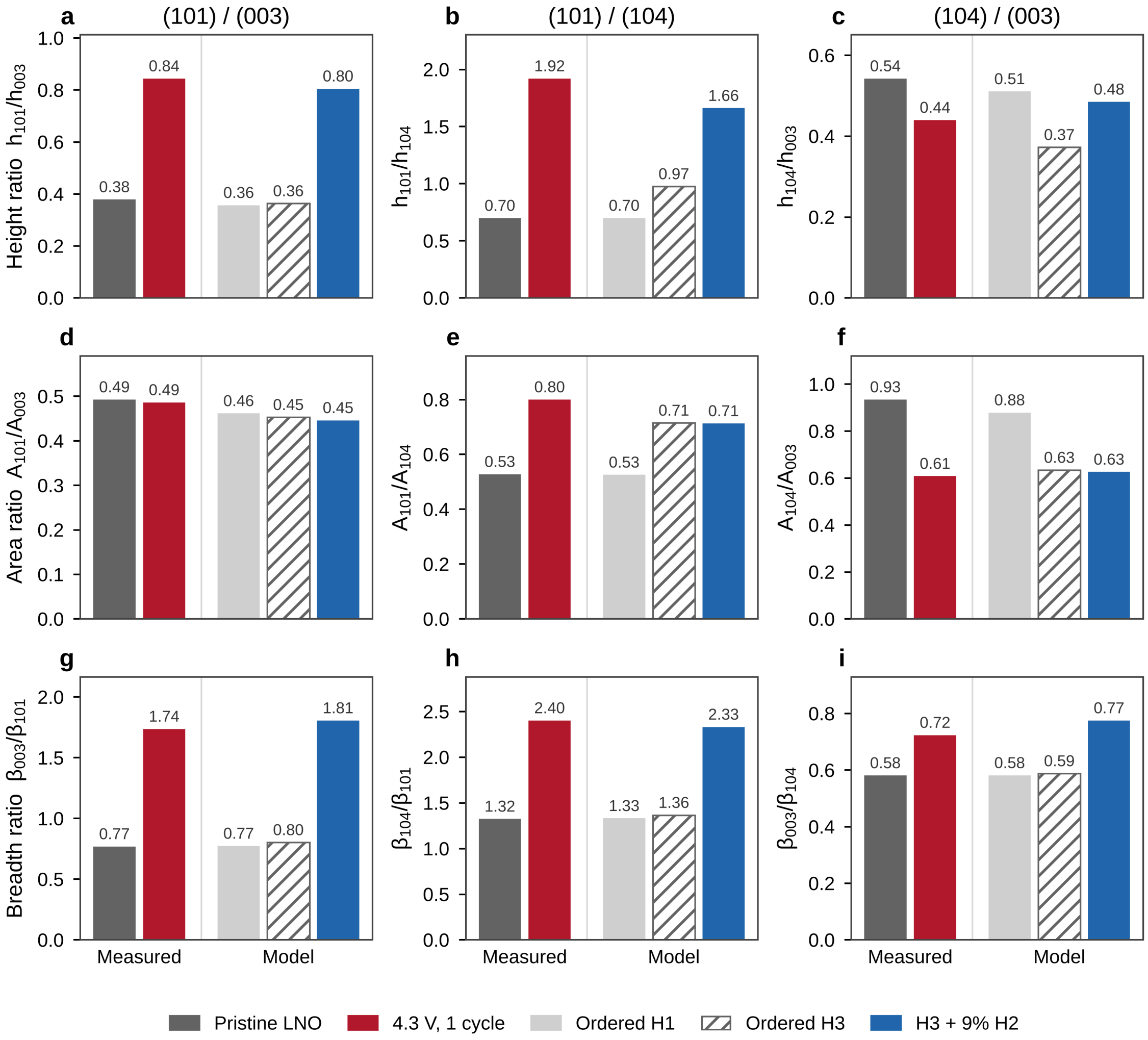

**Figure S5. Height, area and breadth ratios of pristine and charged LNO for all reflection pairs. Measured ratios of pristine LNO and LNO at 4.3 V (first cycle), from background-subtracted data without profile fitting, compared with simulated ordered H1 (for pristine) and ordered H3 and H3 + 9% H2 layers (for 4.3 V), processed identically. The 4.3 V models include the ~9% separate H2 phase present in the sample. Ordered H1 reproduces all nine pristine ratios to within 0.05. For pairs involving 104, the area ratios change on charging because the slab geometry changes, and this change is reproduced by ordered H3. Only two of the three ratios in each column are independent.**

# INSTRUMENTAL RESOLUTION (Cu Kα)

Figures S6 and S7 use idealised SCAN $NiO_2$ slabs with empty gaps, $\Delta d = 0.35$ Å, Cu Kα radiation and 3000-layer stacks.

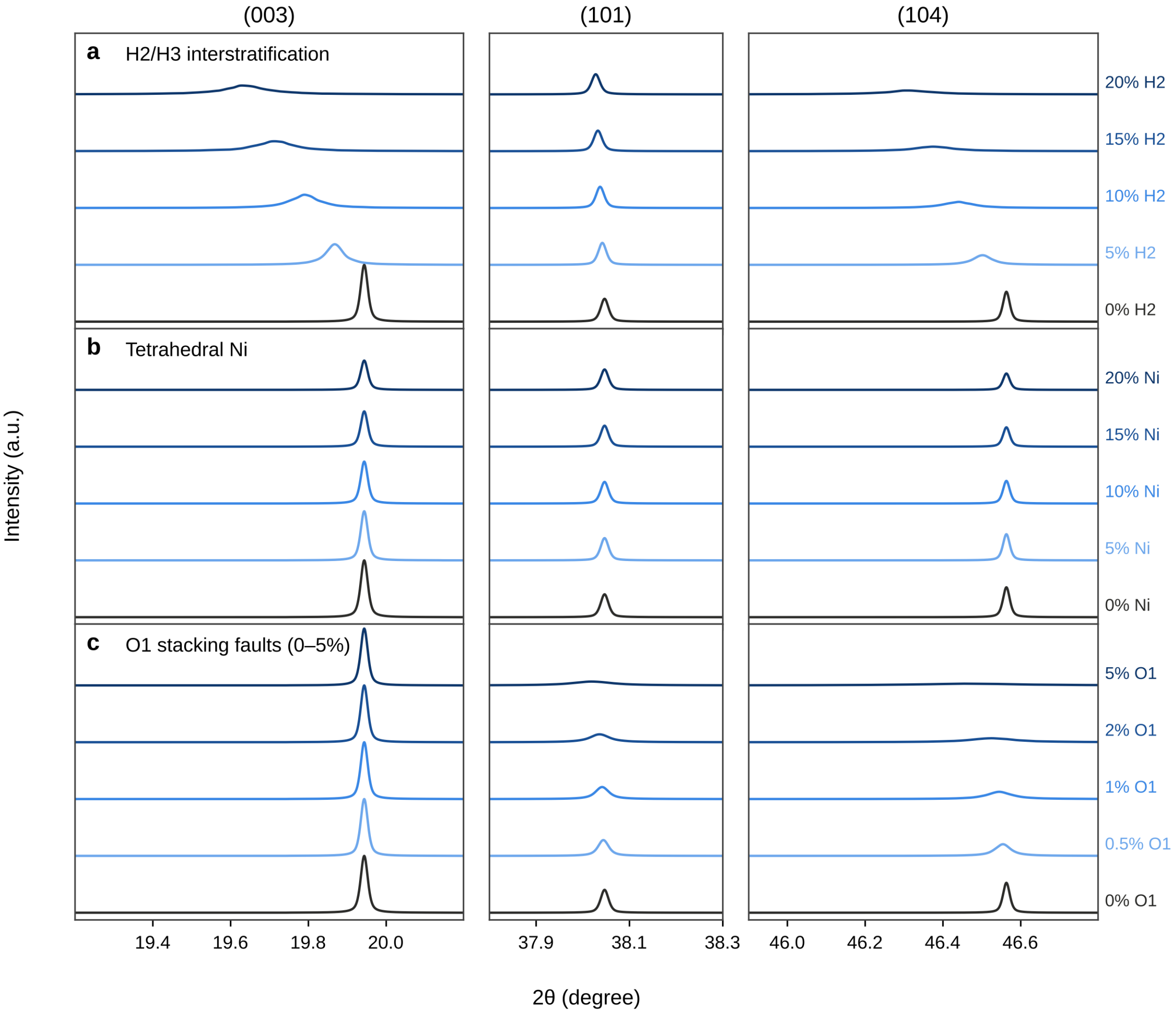

**Figure S6. Simulated reflections at moderate resolution (FWHM 0.02°). (a) H2/H3 interstratification (0–20%), (b) tetrahedral Ni (0–20%) and (c) O1 stacking faults (0–5%). All patterns are normalised to the 003 maximum of pure H3.**

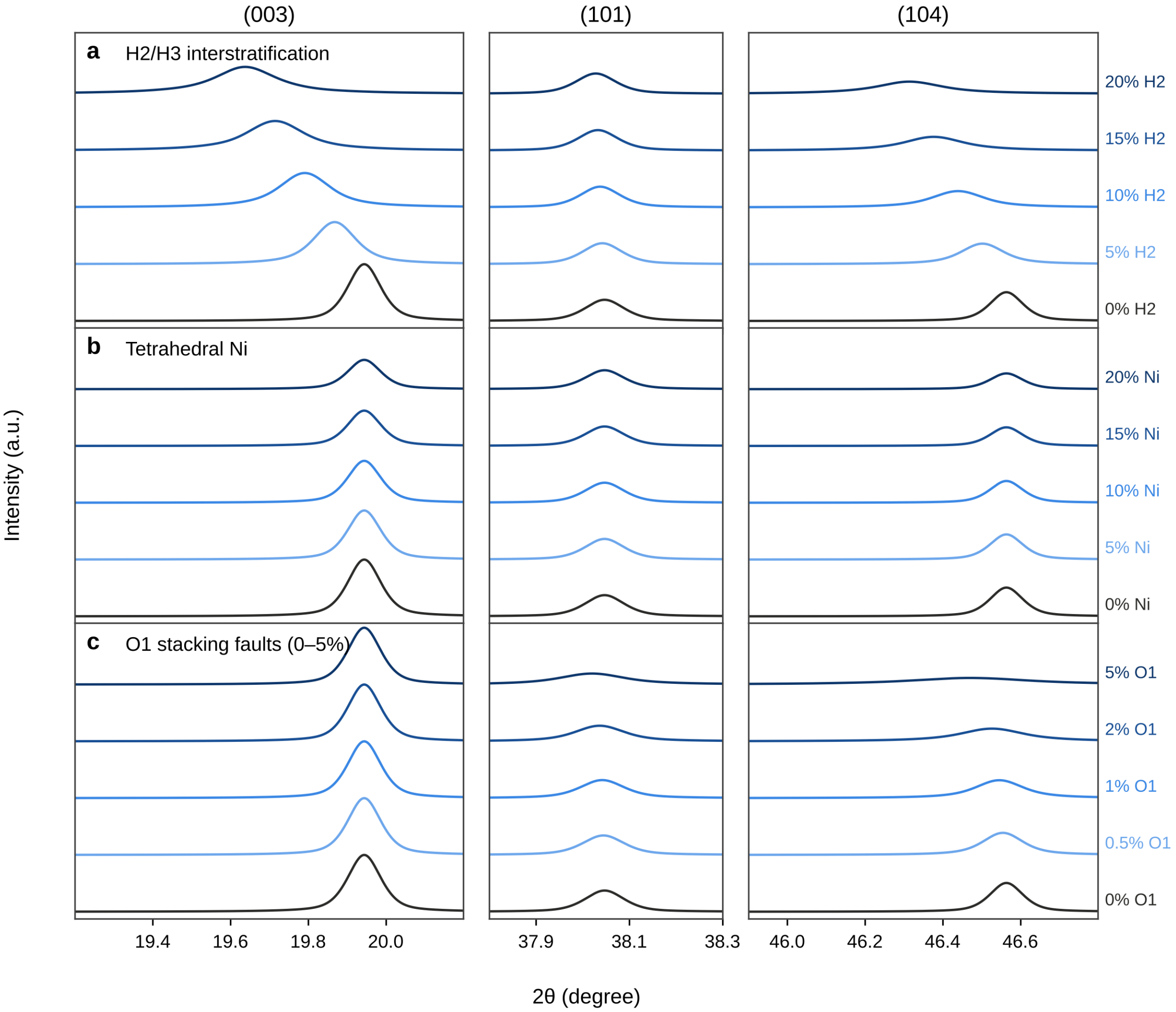

**Figure S7. Simulated reflections at laboratory resolution (FWHM 0.10°). Panels as in Figure S6. At this resolution the instrumental profile dominates the peak shapes.**

# CYCLED SAMPLES

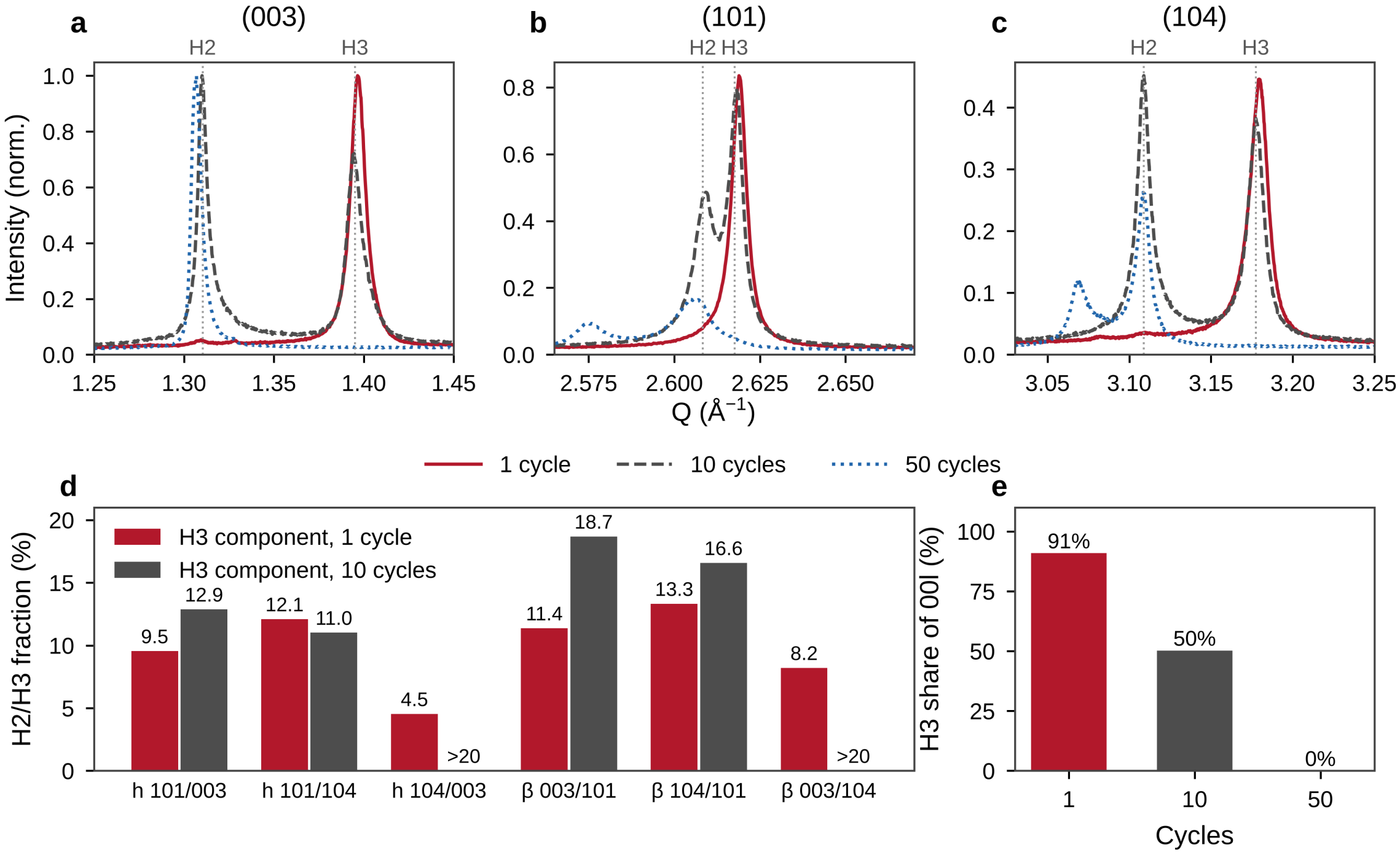

**Figure S8. 4.3 V patterns after 1, 10 and 50 cycles. (a–c) 003, 101 and 104 regions normalised to the strongest 00l peak; dotted lines mark the H2 and H3 positions. (d) Random H2/H3 fraction matching each ratio of the H3 component after 1 and 10 cycles, from two-phase fits with the H2 006 area fixed to 0.057 × the H2 003 area. (e) H3 share of the 00l intensity: 91% (1 cycle), 50% (10 cycles) and 0% (50 cycles). Correcting for the stronger per-layer 003 scattering of H2 layers, the separate H2 phase contains about 7% (1 cycle) and 44% (10 cycles) of the layers.**

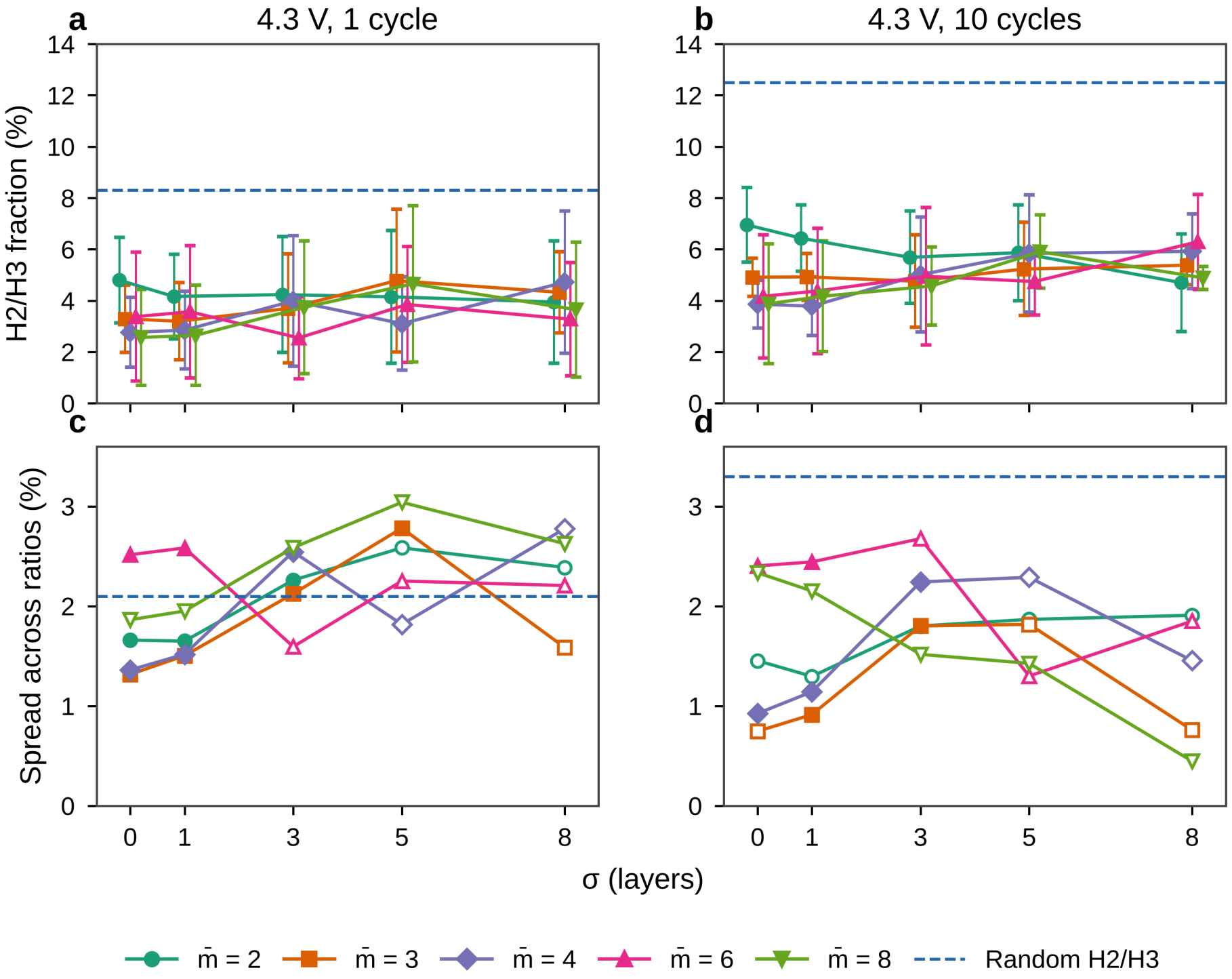

**Figure S9. Clustered H2 layers: dependence on the block-size distribution. (a, b) Mean ± s.d. of the H2 fractions matching the six ratios of the H3 component after 1 and 10 cycles, for Gaussian block-size distributions with mean $\bar{m}$ = 2–8 and standard deviation $\sigma$ = 0–8. (c, d) Spread across ratios; filled symbols indicate that all six ratios are matched. Dashed lines: random H2/H3. Only four of the six ratios are independent.**